\documentclass[runningheads,envcountsect,envcountsame]{llncs}

\usepackage[T1]{fontenc}
\usepackage{amsmath,amssymb,amsfonts}
\usepackage{mathtools}
\usepackage{newtxtext}
\usepackage[varvw]{newtxmath}
\usepackage{graphicx}
\usepackage{booktabs}
\usepackage{xcolor}
\usepackage[ruled,vlined,linesnumbered]{algorithm2e}

\newcommand{\cT}{\mathcal{T}}

\newcommand{\cK}{\mathcal{K}}

\SetKw{Return}{return}

\begin{document}

\title{Robust Decision Support for Sequential Mining Investment under Commodity Price Uncertainty}

\titlerunning{Robust Decision Support for Mining Investment}

\author{\textcolor{black}{Pedro Chumpitaz-Flores\textsuperscript{1}}
  \quad
  \textcolor{black}{Oscar Miranda\textsuperscript{1}}
  \\[2pt]
  \textcolor{black}{\textsuperscript{1}Pontificia Universidad Cat\'olica del Per\'u, Lima, Peru}
}

\authorrunning{Chumpitaz-Flores and Miranda}

\institute{}

\maketitle

\begin{abstract}
Mining projects require large capital commitments, yet commodity prices can change substantially over time. How much can the flexibility to defer development or abandon a project improve its economic viability under adverse prices? We address this question using a multistage robust optimization model in which investment and operating decisions adapt to observed prices. We calibrate adverse price scenarios from historical data and apply the model to a silver mining project. Under the original production capacity assumptions, the project value is negative at moderate price stress when development is immediate and abandonment is prohibited. Giving managers the option to delay development and abandon the project raises its value above zero. The analysis identifies how production capacity and managerial flexibility jointly determine whether investment is economically viable.

\end{abstract}

\section{Introduction}
\label{sec:introduction}

Mining projects require large capital commitments and remain exposed to
uncertainty in future metal prices over long operating horizons
\cite{Savolainen2016}. Much of the development investment is difficult to
reverse once committed \cite{Savolainen2016}, while managers may defer
development, expand capacity, adjust production, or abandon the project as
conditions change. Waiting before an irreversible investment can have economic
value \cite{DixitPindyck1994}, and expansion and abandonment are established
forms of managerial flexibility \cite{Trigeorgis1996}. These decisions have
also been studied in mining applications
\cite{Slade2001,MoelTufano2002,Miranda2017}.

For investment decision support, an important question is how a project should
be managed when commodity prices evolve unfavorably. Robust optimization
evaluates decisions against all realizations included in a specified
uncertainty set \cite{BenTal2009}. We focus on the \emph{worst-case project
value}, defined as the minimum discounted project value over the adverse price
paths considered. Development deferral can postpone capital commitment under
unfavorable conditions, while abandonment can limit further exposure after
development. The practical question is whether, and under which operating
assumptions, these decisions improve worst-case project value enough to
support investment under adverse market conditions.

These decisions must use only information available when they are made. In a
scenario tree, \emph{nonanticipativity constraints} require scenarios with the
same observed history to have the same current decision. Such constraints have
been used in mine planning under commodity-price uncertainty
\cite{Rimele2020}, while adaptive mine-planning models have updated decisions
as geological information becomes available \cite{Armstrong2021}. We use this
structure so that development and operating decisions cannot depend on future
prices.

The uncertainty set is calibrated from historical commodity-price movements.
Observed returns determine moderate and severe adverse price changes, which are
combined into a finite scenario tree. For each stress level, all admissible
price paths are evaluated rather than a random sample. Historical observations
have also been used to inform uncertainty-set construction in robust
optimization \cite{BertsimasGuptaKallus2018}.

These considerations lead to two research questions:

\begin{itemize}

\item \textbf{Under what capacity assumptions do deferral and abandonment
make investment economically viable under adverse prices?}

We compare capacity indexed by planning stage with capacity indexed by time
since development begins. A no-investment option and a four-policy comparison
separate the investment decision from the effects of deferral and abandonment.

\item \textbf{How do deferral and abandonment affect worst-case project value
and project decisions as adverse commodity-price conditions become more
severe?}

We track changes in value, development design and timing, staged investment,
production, expansion, and abandonment.

\end{itemize}

We address these questions with a multistage robust optimization model for
sequential mining investment. Decisions are made as commodity prices are
observed, while nonanticipativity constraints prevent the use of future
information. The flexible policy is compared with a benchmark using the same
information and operating constraints but without development deferral or
abandonment. This comparison measures the joint effect of development
deferral and abandonment while holding information and operating conditions
constant. A separate four-policy analysis then reports the contributions of
deferral and abandonment individually.

The remainder of the paper is organized as follows.
Section~\ref{sec:literature} reviews the related literature.
Section~\ref{sec:model} presents the multistage robust optimization model.
Section~\ref{sec:data} describes the adverse price scenarios.
Section~\ref{sec:benchmark} defines the benchmark policy.
Section~\ref{sec:computational_experiments} reports the computational
experiments and their economic implications, and
Section~\ref{sec:conclusions} concludes.

\section{Literature Review}
\label{sec:literature}

\subsection{Mining project valuation and sequential decision making}

Mining investments combine large capital commitments with uncertainty about
future commodity prices and project conditions \cite{Savolainen2016}. When
investment is difficult to reverse, waiting before committing capital can have
economic value \cite{DixitPindyck1994}. Real-options analysis extends this
reasoning to expansion and abandonment \cite{Trigeorgis1996}. Slade estimates
a real-options model using operating data from Canadian copper mines
\cite{Slade2001}, while Moel and Tufano study opening and closing decisions
for North American gold mines \cite{MoelTufano2002}. Miranda et al. develop a
dynamic valuation model for a junior silver project with development deferral,
expansion, and abandonment \cite{Miranda2017}. Savolainen reviews the broader
metal-mining real-options literature \cite{Savolainen2016}. These studies show
that investment timing and operating flexibility can materially affect
mining-project value.

Optimization models represent production, scheduling, capacity, and investment
decisions explicitly \cite{Newman2010}. Rim\'el\'e et al. model open-pit mine
planning under geological and commodity-price uncertainty using a price
scenario tree with nonanticipativity constraints \cite{Rimele2020}. Armstrong
et al. use rolling-horizon stochastic optimization to update mine-planning
decisions as geological information becomes available
\cite{Armstrong2021}. Our analysis uses sequential decisions for a different
criterion: the worst-case discounted project value under adverse price paths.
The flexible policy and benchmark receive the same information, allowing the
effect of development deferral and abandonment to be compared directly.

\subsection{Robust decision making under uncertainty}

Robust optimization evaluates decisions over a specified set of possible
parameter realizations rather than assigning probabilities to them
\cite{BenTal2009}. Adjustable robust optimization allows some decisions to
adapt after uncertainty is revealed \cite{BenTalAdjustable2004}. In mining,
Lagos et al. apply robust optimization to open-pit production planning under
ore-grade uncertainty and compare it with VaR and CVaR approaches
\cite{LagosEtAl2011}.

The uncertainty set is central to a robust analysis. Bertsimas and Sim develop
a budgeted-uncertainty framework for limiting simultaneous parameter
deviations \cite{BertsimasSim2004}, while Bertsimas, Gupta, and Kallus develop
methods for constructing uncertainty sets from observed data
\cite{BertsimasGuptaKallus2018}. In our model, historical commodity-price
returns determine the adverse price states, which are combined into a finite
scenario tree.

Our study combines managerial flexibility in mining
\cite{Savolainen2016,Miranda2017}, sequential decision making under uncertainty
\cite{Rimele2020,Armstrong2021}, and robust optimization
\cite{BenTal2009}. We use these elements to evaluate how development deferral
and abandonment affect worst-case mining-project value and how investment and
operating decisions change as commodity-price stress becomes more severe.

\section{Robust Decision Support Model}
\label{sec:model}

The model selects a mining development design before future commodity prices
are known and updates investment and operating decisions as prices are
observed. It determines development timing, staged investment, production,
expansion, and abandonment to maximize the worst-case discounted project
value over the adverse price paths considered.

\subsection{Decision setting and information}

Let \(\cT=\{1,\dots,H\}\) denote the project stages. Before the first
commodity-price state is observed, the binary variables \(m^F\) and \(m^G\)
select full or staged development:
\begin{equation}
m^F+m^G=1,
\qquad
m^F,m^G\in\{0,1\}.
\label{eq:development_design}
\end{equation}
The analysis is conditional on undertaking one of these development designs.
At the beginning of each stage, the current commodity-price state is observed
before that stage's decisions are made. Let \(\cK=\{0,1,2\}\), where \(0\)
is the nominal price state and \(1\) and \(2\) are increasingly adverse
states. A price path is
\(\omega=(\omega_1,\dots,\omega_H)\in\cK^H\), and
\(\Omega(\Gamma)\) is the set of paths included at stress level \(\Gamma\),
defined in Section~\ref{sec:data}.

For path \(\omega\), the stage-\(t\) decision vector is
\begin{equation}
y_t^\omega=
\left(
r_t^{F,\omega},
r_t^{G,\omega},
z_t^\omega,
a_t^\omega,
e_t^\omega,
g_t^\omega,
q_t^\omega
\right),
\label{eq:decision_vector}
\end{equation}
where \(r_t^{F,\omega}\) and \(r_t^{G,\omega}\) indicate the start of full
or staged development, \(z_t^\omega\) whether the project is active,
\(a_t^\omega\) abandonment, \(e_t^\omega\) expansion,
\(g_t^\omega\) the second staged investment, and \(q_t^\omega\) production.
All variables except \(q_t^\omega\) are binary, and \(q_t^\omega\ge0\).

Let \(h_t(\omega)=(\omega_1,\dots,\omega_t)\) denote the price history
observed through stage \(t\). Decisions can depend on this history but not on
future prices:
\begin{equation}
h_t(\omega)=h_t(\omega')
\quad\Longrightarrow\quad
y_t^\omega=y_t^{\omega'},
\qquad
t\in\cT.
\label{eq:nonanticipativity}
\end{equation}
These nonanticipativity constraints require the same current decisions for
price paths with the same observed history.

\subsection{Development and operating constraints}

Unless otherwise stated, the following constraints apply to every
\(\omega\in\Omega(\Gamma)\). The selected development design begins exactly
once:
\begin{equation}
\sum_{t=1}^H r_t^{F,\omega}=m^F,
\qquad
\sum_{t=1}^H r_t^{G,\omega}=m^G.
\label{eq:start_exactly_once}
\end{equation}

Project activity begins with development and ends after abandonment:
\begin{equation}
\begin{aligned}
z_1^\omega
&=r_1^{F,\omega}+r_1^{G,\omega},\\
z_t^\omega
&=z_{t-1}^\omega+r_t^{F,\omega}+r_t^{G,\omega}
-a_{t-1}^\omega,
\qquad t=2,\dots,H.
\end{aligned}
\label{eq:activity}
\end{equation}

Abandonment is available only after the project has operated for at least one
stage, before the final stage, and can occur at most once:
\begin{equation}
\begin{aligned}
a_1^\omega&=0,\\
a_H^\omega&=0,\\
a_t^\omega&\le z_{t-1}^\omega,
\qquad t=2,\dots,H-1,\\
a_t^\omega&\le z_t^\omega,
\qquad t=2,\dots,H-1,\\
\sum_{t=1}^H a_t^\omega&\le1.
\end{aligned}
\label{eq:abandonment}
\end{equation}
Abandonment occurs at the end of a stage, after that stage's production, and
the project is inactive thereafter. Abandonment is not available at the end
of the planning horizon.

The second staged investment is available only after staged development has
begun and can occur at most once:
\begin{equation}
\begin{aligned}
g_1^\omega&=0,\\
g_t^\omega&\le z_{t-1}^\omega,
\qquad t=2,\dots,H,\\
g_t^\omega&\le z_t^\omega,
\qquad t=2,\dots,H,\\
g_t^\omega+a_t^\omega&\le1,
\qquad t=2,\dots,H,\\
\sum_{t=1}^H g_t^\omega&\le m^G.
\end{aligned}
\label{eq:stage2}
\end{equation}
The second investment is optional. If it is not undertaken, staged
development continues at the capacity provided by the initial investment.

Expansion is available after full development or, under staged development,
after the second investment, and can occur at most once:
\begin{equation}
\begin{aligned}
e_1^\omega&=0,\\
e_t^\omega&\le z_{t-1}^\omega,
\qquad t=2,\dots,H,\\
e_t^\omega&\le z_t^\omega,
\qquad t=2,\dots,H,\\
e_t^\omega
&\le
\sum_{\tau=1}^{t-1}r_\tau^{F,\omega}
+
\sum_{\tau=1}^{t-1}g_\tau^\omega,
\qquad t=2,\dots,H,\\
e_t^\omega+a_t^\omega&\le1,
\qquad t=2,\dots,H,\\
\sum_{t=1}^H e_t^\omega&\le1.
\end{aligned}
\label{eq:expansion}
\end{equation}

\subsection{Production and project value}

Let \(Q_t^F\) denote production capacity under full development,
\(Q_t^1\) capacity after the initial staged investment, \(Q_t^2\) the
additional capacity from the second staged investment, and \(Q_t^E\) the
additional capacity from expansion. Installed capacity is
\begin{equation}
\begin{aligned}
Q_t^\omega
=&\;
Q_t^F\sum_{\tau=1}^{t}r_\tau^{F,\omega}
+
Q_t^1\sum_{\tau=1}^{t}r_\tau^{G,\omega}\\
&+
Q_t^2\sum_{\tau=1}^{t}g_\tau^\omega
+
Q_t^E\sum_{\tau=1}^{t}e_\tau^\omega.
\end{aligned}
\label{eq:installed_capacity}
\end{equation}

Production is constrained by project activity, installed capacity,
stage-specific production limits, and the cumulative production limit:
\begin{align}
0\le q_t^\omega
&\le \bar q_t z_t^\omega,
\label{eq:q_activity}\\
q_t^\omega
&\le Q_t^\omega,
\label{eq:q_capacity}\\
\sum_{t=1}^{H}q_t^\omega
&\le R.
\label{eq:resource}
\end{align}

Commodity price is the uncertain input in the primary analysis. Operating
costs, production limits, investment costs, and abandonment value are held
fixed. Let \(P_t^\omega\) denote commodity price, \(C_t\) variable operating
cost, \(K^F\) full-development cost, \(K^1\) initial staged-development cost,
\(K^G\) second staged-investment cost, \(K^E\) expansion cost, and \(S\)
abandonment value. Stage cash flow is
\begin{equation}
\begin{aligned}
CF_t^\omega
=&\;
(P_t^\omega-C_t)q_t^\omega
-K^F r_t^{F,\omega}
-K^1 r_t^{G,\omega}\\
&-K^G g_t^\omega
-K^E e_t^\omega
+S a_t^\omega.
\end{aligned}
\label{eq:cash_flow}
\end{equation}
The abandonment value is the net value received when the project is closed
before the end of the planning horizon. No terminal value is assigned at
stage \(H\).

With discount factor \(\delta_t=(1+r)^{-t}\), discounted project value under
path \(\omega\) is
\begin{equation}
\Pi^\omega=\sum_{t=1}^H\delta_t CF_t^\omega.
\label{eq:payoff}
\end{equation}

The flexible policy maximizes the minimum discounted value over all admissible
price paths:
\begin{equation}
\begin{aligned}
V_A(\Gamma)
=
\max\quad &\theta\\
\text{s.t.}\quad
&\theta\le\Pi^\omega,
\qquad \omega\in\Omega(\Gamma),\\
&\text{Eqs.~\eqref{eq:development_design}--\eqref{eq:payoff}}.
\end{aligned}
\label{eq:adaptive_robust_value}
\end{equation}
Thus, \(V_A(\Gamma)\) is the worst-case discounted project value under a policy
that uses only information available at each decision stage.

\section{Data and Adverse Price Scenarios}
\label{sec:data}

\subsection{Project calibration}

The computational case uses the five-period junior silver project in
\cite{Miranda2017} as its calibration basis. Table~\ref{tab:nominal_annual_data}
reports the production basis, nominal silver price, and variable operating
cost, and Table~\ref{tab:nominal_design_parameters} reports the investment
and valuation parameters.

The production basis in Table~\ref{tab:nominal_annual_data} is the annual
sequence from the source case and rises after the initial investment. We
therefore interpret it as a ramp-up from development. The original model
indexes capacity by planning stage, so a stage-3 start uses the third entry
immediately; this requires later planning stages to provide that capacity at
investment. We retain the original formulation for comparison and test
ramp-up indexing in Section~\ref{subsec:additional_analyses}.

\begin{table}[h]
\centering
\caption{Nominal operating inputs for the five-stage project. Production is
in million ounces; prices and variable costs are in USD per ounce.}
\label{tab:nominal_annual_data}
\footnotesize
\setlength{\tabcolsep}{5pt}
\begin{tabular}{@{}rrrr@{}}
\toprule
Stage & Production basis & Nominal price & Variable cost \\
\midrule
1 & 0.051 & 20.894 & 15.000 \\
2 & 0.842 & 21.678 & 15.000 \\
3 & 2.001 & 22.491 & 15.000 \\
4 & 3.337 & 23.335 & 15.000 \\
5 & 3.416 & 24.210 & 15.000 \\
\bottomrule
\end{tabular}
\end{table}

\begin{table}[h]
\centering
\caption{Investment and valuation parameters. Monetary values are in
USD million.}
\label{tab:nominal_design_parameters}
\footnotesize
\setlength{\tabcolsep}{5pt}
\begin{tabular}{@{}lr@{}}
\toprule
Parameter & Value \\
\midrule
Discount rate \(r\) & 19.7\% \\
Full development cost \(K^F\) & 48.0 \\
Initial staged-development cost \(K^1\) & 28.0 \\
Second staged-development cost \(K^G\) & 20.0 \\
Expansion cost \(K^E\) & 20.0 \\
Abandonment value \(S\) & 24.0 \\
\bottomrule
\end{tabular}
\end{table}

The remaining capacity parameters are modeling assumptions for staged
development and expansion:
\begin{equation}
Q_t^1=0.5Q_t^F,
\qquad
Q_t^2=0.5Q_t^F,
\qquad
Q_t^E=0.4Q_t^F,
\qquad
\bar q_t=1.4Q_t^F,
\label{eq:capacity_calibration}
\end{equation}
with cumulative production limit \(R=13.5058\) million ounces.

\subsection{Commodity-price scenarios}

The primary analysis uses 65 monthly observations from the Bloomberg silver
series XAG Curncy from January 2021 through May 2026. We calculate 53 rolling
12-month returns as
\begin{equation}
u_\tau=\frac{p_\tau}{p_{\tau-12}}-1,
\label{eq:annual_returns}
\end{equation}
where \(p_\tau\) is the observed monthly silver price. The nominal state uses
the stage prices in Table~\ref{tab:nominal_annual_data}; the moderate and
severe states use the 10th and 5th percentiles of the observed 12-month
returns, \(-16.3\%\) and \(-21.0\%\), respectively. The corresponding
price multipliers are
\begin{equation}
\lambda_0=1,
\qquad
\lambda_1=0.837,
\qquad
\lambda_2=0.790.
\label{eq:price_multipliers}
\end{equation}
These multipliers are based on historical price changes and are not
probability forecasts.

Each project stage can take a nominal, moderate, or severe price state. These
states receive severity scores \(b_0=0\), \(b_1=1\), and \(b_2=2\). The
scores determine which combinations of adverse states are included at each
stress level and are not probabilities. For
\(\omega=(\omega_1,\dots,\omega_H)\), define
\begin{equation}
B(\omega)=\sum_{t=1}^H b_{\omega_t}.
\label{eq:path_severity}
\end{equation}
The price paths included at stress level \(\Gamma\) are
\begin{equation}
\Omega(\Gamma)
=
\left\{
\omega\in\cK^H:
B(\omega)\le\Gamma
\right\},
\label{eq:uncertainty_tree}
\end{equation}
with stage price
\begin{equation}
P_t^\omega=\widehat P_t\lambda_{\omega_t},
\label{eq:path_price}
\end{equation}
where \(\widehat P_t\) is the nominal silver price at stage \(t\).

For \(H=5\), the full set contains \(3^5=243\) price paths. For
\(\Gamma\in\{0,2,4,6,8,10\}\), the corresponding numbers of admissible paths
are \(1\), \(21\), \(96\), \(192\), \(237\), and \(243\), respectively.
Every path satisfying Eq.~\eqref{eq:uncertainty_tree} is included in the
optimization.

\section{Benchmark Policy}
\label{sec:benchmark}

To evaluate development deferral and abandonment, the flexible policy is
compared with a benchmark that uses the same price scenarios, information,
development alternatives, staged investment, expansion, production, and
operating constraints. The benchmark differs only in requiring development
in the first stage and prohibiting abandonment:
\begin{equation}
\begin{aligned}
r_1^{F,\omega}&=m^F,
&
r_1^{G,\omega}&=m^G,
&&\omega\in\Omega(\Gamma),\\
r_t^{F,\omega}&=0,
&
r_t^{G,\omega}&=0,
&&t=2,\dots,H,\\
a_t^\omega&=0,
&&&t\in\cT.
\end{aligned}
\label{eq:benchmark_restrictions}
\end{equation}

All other decisions satisfy the same constraints as the flexible policy.
Let \(V_B(\Gamma)\) denote the worst-case project value of the benchmark.
The difference between the flexible and benchmark policies is
\begin{equation}
\Delta V(\Gamma)=V_A(\Gamma)-V_B(\Gamma).
\label{eq:value_timing_abandonment}
\end{equation}
Because the policies differ only in development deferral and abandonment,
\(\Delta V(\Gamma)\) measures their joint effect on conditional worst-case
project value. These values require one development design to be undertaken
and do not include a no-investment alternative.

\section{Computational Experiments}
\label{sec:computational_experiments}

The silver-price calibration is the primary case. We solve the flexible and
benchmark policies for \(\Gamma\in\{0,2,4,6,8,10\}\), where higher values
represent increasingly adverse price conditions. All admissible price paths
are included at each stress level. We compare worst-case project values and
investment and operating decisions. The primary instances were implemented in
Python 3.13.15 using SciPy 1.16.3 and solved with the HiGHS mixed-integer
solver on an Intel Xeon 2.20 GHz processor with 12 GiB of RAM. The additional
analyses reported below used Python 3.11.7 and SciPy 1.11.4. Before running
them, both primary-policy values were reproduced at every stress level to
within \(4.7\times10^{-14}\). The relative MIP gap tolerance was \(10^{-9}\),
and all reported instances were solved to optimality.

\subsection{Worst-case project value}
\label{subsec:main_results}

\begin{figure}[h]
\centering
\includegraphics[width=\linewidth]{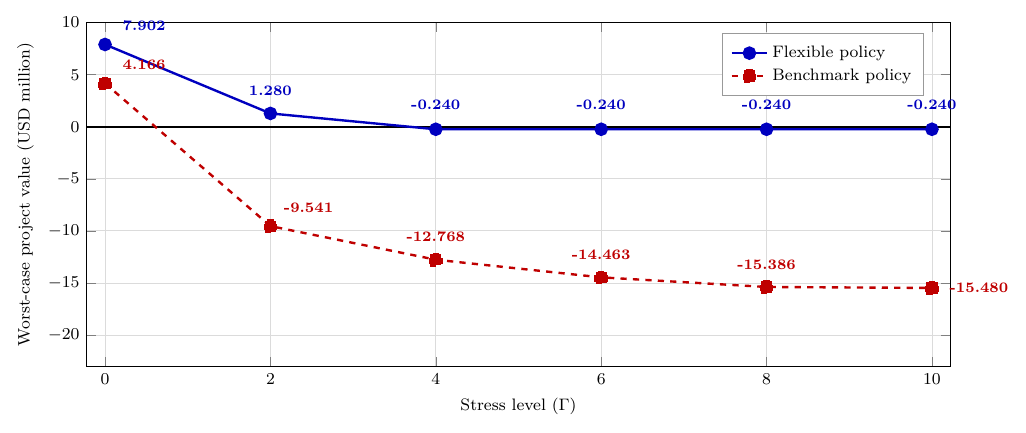}
\caption{Conditional worst-case values under the original capacity formulation
(USD million).}
\label{fig:main_results}
\end{figure}

Figure~\ref{fig:main_results} compares the conditional worst-case project
values of the flexible and benchmark policies under the original
planning-stage capacity formulation.

Under this primary formulation, the difference between the policies is USD
\(3.737\) million with no adverse price stress (\(\Gamma=0\)) and USD
\(15.240\) million at the highest tested stress level (\(\Gamma=10\)). At
moderate stress (\(\Gamma=2\)), the benchmark has a negative conditional
value while the flexible policy remains positive. At the higher stress levels,
both conditional values are negative, but the flexible value remains higher.
From \(\Gamma=4\) onward, the flexible value remains approximately USD
\(-0.240\) million, whereas the benchmark value continues to decrease.
Additional adverse price paths introduced beyond this stress level do not
further reduce the flexible conditional value.

\subsection{Project decisions under increasing price stress}
\label{subsec:policy_results}

Table~\ref{tab:policy_results} compares the flexible-policy decisions with no
adverse price stress (\(\Gamma=0\)) and at the intermediate stress level
\(\Gamma=4\). These two cases have unique worst-case price paths. At the
other stress levels, several price paths attain the same worst-case value.

\begin{table}[h]
\centering
\caption{Flexible-policy decisions at selected stress levels. Production is
in million ounces.}
\label{tab:policy_results}
\footnotesize
\setlength{\tabcolsep}{5pt}
\begin{tabular}{@{}rlrrrr@{}}
\toprule
\(\Gamma\) &
Design &
Start stage &
Expansion &
Abandonment &
Production \\
\midrule
0 & Full   & 3 & 4 & -- & 11.455 \\
4 & Staged & 3 & -- & 4 &  2.669 \\
\bottomrule
\end{tabular}
\end{table}

The selected development design is full development with no adverse price
stress and staged development at every positive stress level. In the two
cases reported in Table~\ref{tab:policy_results}, development begins in
stage 3. Production decreases from \(11.455\) million ounces with no adverse
price stress to \(2.669\) million ounces at the intermediate stress level.
In the first case, the project expands in stage 4 and is not abandoned. At
the intermediate stress level, the second staged investment and expansion are
not exercised, and the project is abandoned at the end of stage 4.

\subsection{Robustness checks}
\label{subsec:robustness}

We test sensitivity to the silver-price calibration and baseline financial
assumptions. The same historical-quantile procedure applied to Bloomberg gold
(XAU Curncy) and copper (LMCADS03 Comdty) gives moderate and severe price
multipliers of \((0.973,0.952)\) and \((0.862,0.835)\), respectively; all
other project parameters remain unchanged. Investment costs are increased by
\(27.9\%\) and \(37.5\%\), the 75th and 90th percentiles of pooled annual
capital-expenditure changes for BHP, Newmont, and Pan American Silver over
FY2017--FY2025. These are stress magnitudes, not project-specific estimates.
We also vary the discount rate from \(19.7\%\) to \(15\%\) and \(25\%\), and
the abandonment value from USD \(24\) million to USD \(18\) million and USD
\(30\) million. All checks use \(\Gamma=4\).

\begin{table}[h]
\centering
\caption{Conditional worst-case values in the robustness checks at
\(\Gamma=4\). Monetary values are in USD million.}
\label{tab:robustness}
\footnotesize
\setlength{\tabcolsep}{5pt}
\begin{tabular}{@{}llrrr@{}}
\toprule
Analysis & Case & \(V_B\) & \(V_A\) & \(\Delta V\) \\
\midrule
Baseline
& Silver
& -12.768 & -0.240 & 12.528 \\
\addlinespace
Price calibration
& Gold
&  -0.648 &  4.977 &  5.625 \\
& Copper
& -11.367 &  1.227 & 12.593 \\
\addlinespace
Investment costs
& \(+27.9\%\)
& -19.302 & -4.801 & 14.502 \\
& \(+37.5\%\)
& -21.538 & -6.361 & 15.177 \\
\addlinespace
Discount rate
& \(15.0\%\)
& -11.905 &  0.397 & 12.302 \\
& \(25.0\%\)
& -13.429 & -0.750 & 12.679 \\
\addlinespace
Abandonment value
& \(18\)
& -12.768 & -3.163 &  9.605 \\
& \(30\)
& -12.768 &  2.683 & 15.451 \\
\bottomrule
\end{tabular}
\end{table}

The flexible policy has a higher conditional value in every robustness case.
Its value is positive under the gold and copper calibrations, a \(15\%\)
discount rate, and a USD \(30\) million abandonment value; it is negative in
the baseline and the remaining financial cases. Thus, flexibility improves
conditional value but does not guarantee a nonnegative project value.

\subsection{No-investment option, capacity timing, and separate flexibility effects}
\label{subsec:additional_analyses}

We add three analyses without changing the primary formulation. First, for any
value conditional on investment \(V\), we report
\(V^+=\max\{0,V\}\), the worst-case value with a no-investment option. This
calculation is performed after optimization and does not add a decision
variable or change the original model. Second, for
\(\Gamma\in\{2,4\}\), we index the capacity profiles
\(Q^F,Q^1,Q^2,Q^E\) and \(\bar q\) by elapsed stages since development
begins rather than by planning stage. Thus, development in stage \(s\) uses
the first capacity entry in stage \(s\), the second in stage \(s+1\), and so
forth; the cumulative production limit and all other constraints remain
unchanged. Third, using the original capacity formulation, we compare four
policies: neither deferral nor abandonment, deferral only, abandonment only,
and both. The ``Neither'' and ``Both'' columns in Table~\ref{tab:ablation}
correspond to the original benchmark and flexible policies, respectively.

\begin{table}[h]
\centering
\caption{Values conditional on investment for the four policies and \(V^+\)
for the benchmark and flexible policies. Monetary values are in USD million.}
\label{tab:ablation}
\scriptsize
\setlength{\tabcolsep}{3.5pt}
\begin{tabular}{@{}rrrrrrr@{}}
\toprule
\(\Gamma\) & Neither & \shortstack{Deferral\\only} &
\shortstack{Abandonment\\only} & Both &
\shortstack{Neither\\\(V^+\)} & \shortstack{Both\\\(V^+\)} \\
\midrule
0  &   4.166 &  7.902 &  4.166 &  7.902 & 4.166 & 7.902 \\
2  &  -9.541 & -4.562 & -3.698 &  1.280 & 0     & 1.280 \\
4  & -12.768 & -7.195 & -5.592 & -0.240 & 0     & 0     \\
6  & -14.463 & -7.992 & -5.966 & -0.240 & 0     & 0     \\
8  & -15.386 & -7.992 & -5.987 & -0.240 & 0     & 0     \\
10 & -15.480 & -7.992 & -5.987 & -0.240 & 0     & 0     \\
\bottomrule
\end{tabular}
\end{table}

Table~\ref{tab:ablation} shows that each decision improves value conditional on
investment at every positive stress level. At \(\Gamma=2\), deferral only
gives USD \(-4.562\) million, abandonment only USD \(-3.698\) million, and
both USD \(1.280\) million. Both decisions are therefore needed for a positive
value in this configuration. Their separate gains relative to using neither
decision add to the joint gain within numerical tolerance, so there is no
evidence of a positive interaction. From \(\Gamma=4\) onward, all four values
are negative and \(V^+=0\) for both main policies.

\begin{table}[h]
\centering
\caption{Sensitivity to capacity indexing. Monetary values are in USD million.}
\label{tab:capacity_timing}
\scriptsize
\setlength{\tabcolsep}{4pt}
\begin{tabular}{@{}rrrrrrr@{}}
\toprule
& \multicolumn{2}{c}{Planning stage} &
\multicolumn{4}{c}{Time since development} \\
\cmidrule(lr){2-3}\cmidrule(l){4-7}
\(\Gamma\) & Benchmark & Flexible & Benchmark & Flexible &
\shortstack{Benchmark\\\(V^+\)} & \shortstack{Flexible\\\(V^+\)} \\
\midrule
2 &  -9.541 &  1.280 &  -9.541 & -3.698 & 0 & 0 \\
4 & -12.768 & -0.240 & -12.768 & -3.892 & 0 & 0 \\
\bottomrule
\end{tabular}
\end{table}

The benchmark is unchanged: development begins in stage 1.
Indexing capacity by time since development reduces the flexible value by USD
\(4.978\) million at
\(\Gamma=2\) and USD \(3.652\) million at \(\Gamma=4\), yielding USD
\(-3.698\) million with a stage-1 start and USD \(-3.892\) million with a
stage-3 start, respectively. Thus, the sign change at \(\Gamma=2\) depends on
the original capacity assumption. The flexible value remains higher than the
benchmark, but neither policy supports investment under capacity indexed by
time since development; \(V^+=0\) in both cases.

\subsection{Value of flexibility with a no-investment option}
\label{sec:outside}

The benchmark requires immediate development and prohibits abandonment.
The flexible policy can follow the same decisions, so \(V_A\ge V_B\)
at each stress level \(\Gamma\). Using the no-investment option in
Section~\ref{subsec:additional_analyses}, the gain from flexibility before
the firm commits to the project is
\begin{equation}
V_A^+-V_B^+=
\begin{cases}
0 & \text{if } V_A\le 0,\\
V_A & \text{if } V_B\le 0<V_A,\\
V_A-V_B & \text{if } 0<V_B.
\end{cases}
\label{eq:outside}
\end{equation}

Under planning-stage capacity, the gain conditional on investment
increases from USD 10.821 million at \(\Gamma=2\) to USD 12.528 million
at \(\Gamma=4\) (Table~\ref{tab:ablation}). Over the same two stress
levels, the gain in Eq.~\eqref{eq:outside} falls from USD 1.280 million
to zero. At the higher stress level, the firm can avoid the entire
benchmark loss by declining the project.

\paragraph{Stress level at which investment ceases to be profitable.}
For each policy, we seek the first integer stress level at which
the worst-case value conditional on investment, \(V(\Gamma)\), falls
to zero or below. In the silver case, this threshold is
\[
\Gamma^*=\min\{\Gamma\in\{0,\ldots,10\}: V(\Gamma)\le 0\}.
\]
The experiments cover only even stress levels. We can bound the
threshold because every price path at a lower stress level also occurs
at a higher one (Eq.~\eqref{eq:uncertainty_tree}). For a fixed capacity
profile, any plan feasible at the higher level remains feasible on the
smaller set of paths. Removing paths cannot reduce its worst-case value.
Thus, \(V(\Gamma_1)\ge V(\Gamma_2)\) whenever \(\Gamma_1<\Gamma_2\).

Under planning-stage capacity, Table~\ref{tab:ablation} places the
benchmark threshold \(\Gamma_B^*\) in \(\{1,2\}\) and the flexible
threshold \(\Gamma_A^*\) in \(\{3,4\}\). Flexibility therefore extends
the range of stress levels at which investment is profitable by at
least one level.

When capacity is indexed by time since development, both policies can
follow the profitable benchmark plan at \(\Gamma=0\), since development
begins in stage 1. Both conditional values are negative at \(\Gamma=2\)
(Table~\ref{tab:capacity_timing}). The two thresholds thus lie in
\(\{1,2\}\). The conditional project values at \(\Gamma=1\) would determine whether
flexibility extends the profitable range under this capacity assumption.

\section{Conclusion}
\label{sec:conclusions}

This paper evaluates mining investment under commodity-price uncertainty with
a robust model. For silver, deferral and abandonment each improve worst-case
value, but neither alone supports investment at moderate stress. Together they
give a positive value under planning-stage capacity, without evidence of
positive interaction. The production profile is a ramp-up after development,
making capacity indexed from the development start the more direct physical
interpretation; under it, value is negative. At \(\Gamma\geq4\), the
no-investment option gives both policies zero value. Flexibility improves
outcomes, but its support for investment depends on capacity timing, prices,
and financial assumptions.

\end{document}